\documentclass[aps,prb,
twocolumn, 
               a4paper,amsmath,amssymb,superscriptaddress]{revtex4-1}

\usepackage[utf8]{inputenc}
\usepackage[english]{babel}
\usepackage{graphicx}
\usepackage{feynmp}
\usepackage{bm}
\usepackage{color}

\usepackage{color}
\definecolor{Green}{rgb}{0,0.7,0}

\newcommand{\ET}{$\alpha$-(BEDT-TTF)$_2$I$_3$}
\newcommand{\bk}{\bm{k}}

\newcommand{\ep}{\epsilon }

\newcommand{\g}{\gamma }
\newcommand{\bq}{\bm{q}}

\newcommand{\muz}{\mu_0}

\newcommand{\ETb}{$\alpha$-(ET)$_2$I$_3$ }
\newcommand{\ETbz}{$\alpha$-(ET)$_2$I$_3$}

\newcommand{\suzum}[1]{\textcolor{black}{#1}}
\newcommand{\suzu}[1]{\textcolor{black}{#1}}

\begin{document}

\title{
Effect of doping on Seebeck coefficient  of Dirac electrons in organic conductors $\alpha$-(ET)$_2$I$_3$ 
under hydrostatic pressure 
}


\author{Yoshikazu \surname{Suzumura}}
\email{suzumura.yoshikazu.k7@a.mail.nagoya-u.ac.jp} 
 \affiliation{Department of Physics, Nagoya University,
             Nagoya 464-8602, Japan}            
\author{Takao \surname{Tsumuraya}}
\email{tsumu@kumamoto-u.ac.jp} 
 \affiliation{Magnesium Research Center, Kumamoto University, Kumamoto 860-8555, Japan} 
\author{Masao \surname{Ogata}}
\email{ogata@phys.s.u-tokyo.ac.jp} 
 \affiliation{Department of Physics, University of Tokyo, Bunkyo, Tokyo 113-0033, Japan} 
\affiliation{
 National Institute of Advanced Industrial Science and Technology (AIST), Tsukuba, Ibaraki 305-8568, Japan}

\begin{abstract}
\suzu{
We calculate the effect of doping   on Seebeck coefficient $S$  of Dirac electrons in organic conductors $\alpha$-(ET)$_2$I$_3$ under hydrostatic pressure,  where ET [=BEDT-TTF=bis(ethylenedithio)tetrathiafulvalene]. Seebeck coefficient, $S=L_{12}/(TL_{11})$, with $T$ being temperature  is  given by  a ratio of the thermoelectric conductivity $L_{12}$ to the electric conductivity $L_{11}$. 
 The electron doping $(\rho > 0)$ increases the chemical potential  from that of the three-quarter-filled band. The $T$ dependence of $S$ is evaluated  using  a tight-binding model derived from first principles.
 It is shown that the $x$ component of  $S$  is always positive for $\rho  = 0$    and   $S$  in the presence of  doping  decreases   at low temperatures leading to the sign change of $S$ at $T = T_c$ [$S(T_c)$ = 0]. 
With increasing $\rho$. $T_c$ increases,  where 
 the relevance  to the experiment is discussed. 
}
 \end{abstract}


\maketitle


\section{Introduction}
Two-dimensional Dirac electrons
 have been studied 
 extensively.~\cite{Novoselov2005_Nature438}  
In organic conductors with a Dirac cone~\cite{Kajita_JPSJ2014}  
 for \ETb [ET = BEDT-TTF=bis(ethylenedithio)tetrathiafulvalene],  
   the zero gap state between the conduction and 
   valence bands~\cite{Kobayashi2005,Katayama2006_JPSJ75} 
      is obtained  due to three-quarter filled band. 
 Such a Dirac cone has been shown  using 
   first-principles calculation~\cite{Kino2006}   
     and a H\"ukel method.~\cite{Kondo2009} 

The transport properties of such organic conductors 
 have been examined for the electric conductivity
  $\sigma(T)$~\cite{Katayama2006_Feb} 
    with $T$ being a temperature and 
   the Seebeck coefficient $S$,~\cite{Suzumura_PRB_2023,JPSJ_2024} 
 where the linear response theory~\cite{Kubo_1957,Luttinger1964}  provides 
  $S=L_{12}/(TL_{11})$,~\cite{Ogata_Fukuyama,Fukuyama2024} 
  with $L_{12}$ being  a thermoelectric conductivity  and 
   $L_{11} = \sigma(T)$. 
The sign of $S$ is determined by that of $L_{12}$, which 
 is the coefficient of  temperature gradient for  the electric current. 
 $L_{12}$ is determined by the competition 
 between thermally excited  electrons and holes. 
 A  previous theoretical calculation without doping,~\cite{JPSJ_2024}
  showed  that  the Seebeck coefficient for \ETb 
 under hydrostatic pressure is  almost  positive  at finite temperatures. 
 Regarding experiments on the Seebeck coefficient of \ET, 
  there have been two studies, which exhibit a difference in 
    the $T$ dependence of $S$. 
   One shows the sign change at low  $T$,~\cite{Tajima_Seebeck} 
 while the other remains $S > 0$ 
 even at lower temperatures.~\cite{Konoike2013}     

 The purpose of the present paper is to clarify  
  the origin of this difference~\cite{Tajima_Seebeck,Konoike2013}
 by examining 
  the doping dependence of $S$. 
 We show that 
 the origin is ascribed to  sample dependence 
  followed by  a doping of I$_3$. 
  We examine  if the Seebeck coefficient of \ETb under hydrostatic pressure 
   increases  or decreases in the presence of doping $\rho$. 
 In Sec. II, formulation is given and  the  doping dependence of Seebeck 
 coefficient  is shown in Sec III.  In Sect. IV, summary and relevance to the experiment are given.

\begin{figure}
  \centering
\includegraphics[width=6cm]{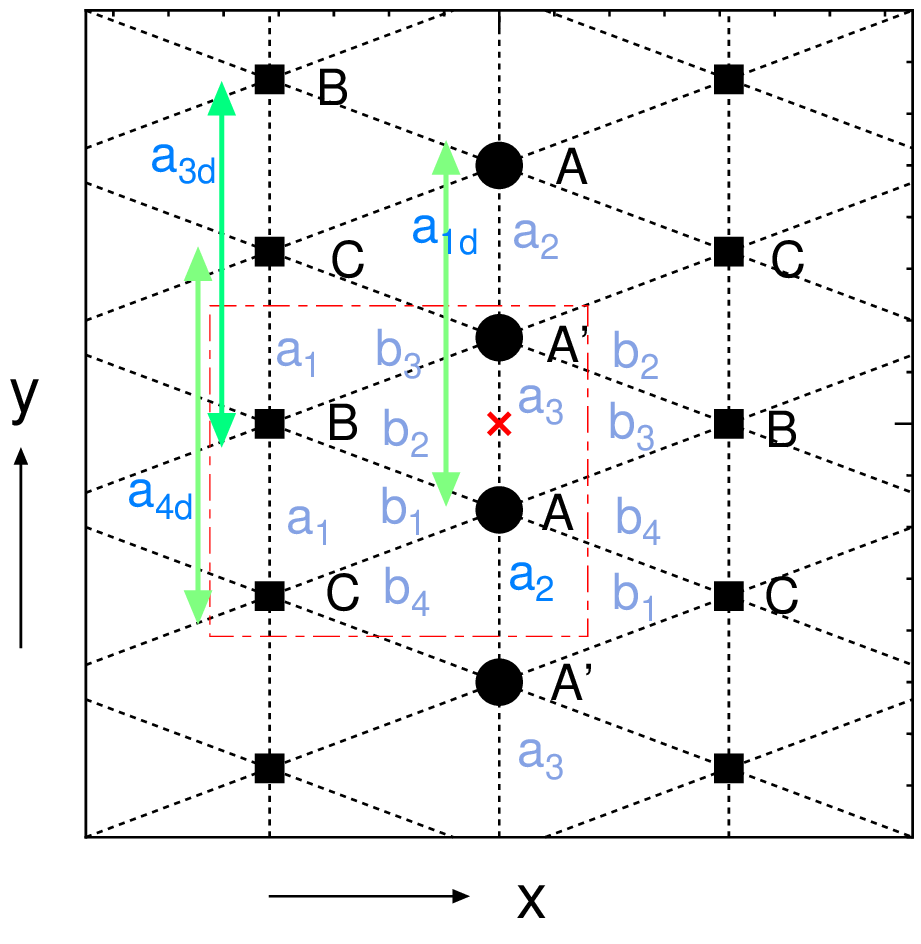}
     \caption{(Color online)
Crystal structure of \ET.~\cite{JPSJ_2024}
 There are four molecules A, A', B, and C in a unit cell (dot dash line).
The unit cell forms a square lattice, 
 that is shown by the dot-dashed red line, 
 whereas  each molecule is located on the triangular lattice point. Transfer energies are given as $a_1, \cdots, b_4$  for the nearest-neighbor (NN) sites and $a_{1d}$, $a_{3d}$, and $a_{4d}$ for the next-nearest-neighbor (NNN) sites. The cross denotes an inversion center between A and A'. $x$ ($y$) denotes a coordinate  perpendicular to (along) a molecular stacking  direction. 
 }
\label{fig1}
\end{figure}

\section{Formulation}

We consider a two-dimensional Dirac electron system per spin, 
  given by~\cite{JPSJ_2024} 
\begin{equation}
H = H_0  + H_{\rm p} +  H_{\rm e-p} +H_{\rm imp} \; . 
\label{eq:H}
\end{equation}
Here, $H_0$ describes a tight-binding (TB) model  of  the  organic conductor  consisting of four  molecules per unit cell. 
 The second term denotes the harmonic phonon, 
 the third term is  the e--p interaction,  
   and $H_{\rm imp}$ denotes a normal  impurity  scattering.

The TB model $H_0$ without spin degrees of freedom  is expressed as 
\begin{eqnarray}
H_0 &=& \sum_{i,j = 1}^N \sum_{\alpha, \beta}
 t_{i,j; \alpha,\beta} a^{\dagger}_{i,\alpha} a_{j, \beta},
\label{eq:Hij}
\end{eqnarray}
where $t_{i,j; \alpha,\beta}$ depicts the transfer energy in Fig.~\ref{fig1}. 
$N$ is the total number of unit cells  and   $a^{\dagger}_{i, \alpha}$ denotes a creation operator of an electron  on a molecule $\alpha$ in the $i$-th 
 unit cell. 

 The  transfer energy is provided 
 by~\cite{Tsumuraya_Suzumura}
\begin{eqnarray}
t_{\alpha,\beta}(\mathbf{R})=\langle\phi_{\alpha,0}|H_{k}|\phi_{\beta,\mathbf{R}} \rangle ,
\label{equ1}
\end{eqnarray}
 \suzum{
which is evaluated in terms of DFT calculation ~\cite{HK1964,KS1965,Marzari1997,Isouza2001,PAW1994,Kresse_VASP1996,
Kresse_Joubert_PAW1999,GGAPBE}. 
}      
$H_{k}$ is the one-body part of the \textit{ab initio} Hamiltonian 
 for \ETbz.~\cite{Kino2006} 
 $\phi_{\alpha,\mathbf{R}}$ 
     denotes the maximally localized Wannier function (MLWF) 
        spread over the BEDT-TTF molecule with $\alpha$ ($\beta$)
       representing distinct 
    MLWFs.  $\mathbf{R}$ indicates the location of the $j$-th unit cell 
        relative to the $i$-th unit cell.
  Based on an experimental structure measured at 1.76 GPa~\cite{Kondo2009,Alemany}, with structural optimization performed for hydrogen positions,
 the transfer energies  are estimated   as  follows.~\cite{JPSJ_2024}
 $a_1 = -0.0122$, 
 $a_2 = 0.0237$, 
 $a_3 = -0.0525$, 
 $b_1 = 0.1507$, 
 $b_2 = 0.1330$, 
 $b_3 = 0.0198$, 
 $b_4 = 0.0570$, 
 $a_{1d} = 0.0130$,  
 $a_{3d} = 0.0031$,  
 $a_{4d} = 0.0186$,  
 $t_{\rm BB} = -0.0191$,  
 $t_{\rm CC} = -0.0689$,  
where  $t_{\rm AA}$=$t_{\rm AA'}=0$ is taken for the 
 freedom of the chemical potential. 
 All the energies are scaled by eV. 
 $H_0$  is diagonalized by  $H_0 |\g> =  E_\g |\g> $,
 i.e.,   
\begin{eqnarray}
\label{eq:eigen_eq}
\sum_{\beta} h_{\alpha,\beta}(\bk) d_{\beta \g(\bk)}
   &=& E_{\g}(\bk) d_{\alpha \g} (\bk)  \; , 
 \label{eq:E_alpha}
\end{eqnarray}
where  $h_{\alpha,\beta}(\bk)$ 
  is the Fourier transform of Eq.~(\ref{eq:Hij}).  
  $E_\g$ ($\g$ = 1, 2, 3 and 4)   denotes the band energy with 
    descending order.

 Since the Seebeck coefficient $S_\nu$ ($\nu$ = $x$ and $y$)
is obtained from a linear response theory,~\cite{Kubo_1957,Luttinger1964}
 we examine  
 $S_{\nu}(T) =  L_{12}^{\nu} / (T L_{11}^{\nu})$,~\cite{Ogata_Fukuyama}  
  where $L_{11}^{\nu}$ and $L_{12}^{\nu}$ are calculated 
  using the Sommerfeld--Bethe relation 
  in the same way as we performed in the case of
    uniaxial pressure.\cite{Suzumura_PRB_2023} 
The electric conductivity and 
the thermoelectric conductivity  
  are respectively written as, 
~\cite{Ogata_Fukuyama,Fukuyama2024}
\begin{eqnarray}
L_{11}^{\nu} &=&  \sigma_{\nu}(T) = 
              \int_{- \infty}^{\infty} d \ep  
            \left( - \frac{\partial f(\ep - \mu) }{\partial \ep} \right)
         \times  
\sigma_{\nu}(\epsilon,T)  \; ,
        \nonumber \\
    \label{eq:L11}
                                           \\
 L_{12}^{\nu} &=&  \frac{-1}{e}
              \int_{- \infty}^{\infty} d \ep  
  \left( - \frac{\partial f(\ep -\mu) }{\partial \ep} \right)
         \times (\ep - \mu) \sigma_{\nu}(\ep,T)   
  \; , \nonumber  \\
          \label{eq:L12}
\end{eqnarray}
 where $\mu$ denotes the chemical potential. 
$f(x)= 1/[\exp[(x/T) +1]$ with $k_{B}$=1 
 and $e (>0)$ denotes a charge of electron. 
 The electric conductivity per spin 
 is given by  $\sigma_\nu(T)$. 
 In Eqs.~(\ref{eq:L11}) and (\ref{eq:L12}), 
 $\sigma_{\nu}(\epsilon,T)$ 
 denotes the spectral conductivity 
defined  by~\cite{Katayama2006_Feb,Suzumura_PRB_2023}  
\begin{eqnarray}
 \sigma_{\nu}(\epsilon,T) &\equiv&
 \frac{e^2 }{\pi \hbar N}  \sum_{\gamma, \gamma'}  \sum_{\bk}
  v^\nu_{\gamma \gamma'}(\bk)^* 
  v^{\nu}_{\gamma' \gamma}(\bk) \nonumber \\
    \nonumber \\
   &  \times &
     \frac{\Gamma_\g}{(\ep - E_{\gamma}(\bk))^2 + \Gamma_\g^2} \cdot 
 \frac{\Gamma_{\g'}}{(\ep - E_{\gamma'}(\bk))^2 +  \Gamma_{\g'}^2}
  \; ,  \nonumber 
  \label{eq:spectral_def}
\\
\end{eqnarray}
 with $v^{\nu}_{\gamma \gamma'}(\bk)  =  \sum_{\alpha \beta}$
 $d_{\alpha \gamma}(\bk)^* (\partial h_{\alpha \beta}/\partial k_{\nu})
 d_{\beta \gamma'}(\bk).$ 
$\sigma_{\nu}(\epsilon,T)$  is expressed 
 in terms of the conduction band $(\ep > \mu)$ 
  and  valence band $\ep < \mu)$.~\cite{Suzumura_PRB_2023} 
$\Gamma_\g$ denotes the damping of electrons in the $\g$ band. $h = 2 \pi \hbar$ is  Planck's constant,

To calculate the spectral conductivity, we need the $T$ dependence of $\Gamma_\g$. We assume 
\begin{eqnarray}
\Gamma_{\g}  = \Gamma + \Gamma_{\rm ph}^{\g} \; ,
\label{eq:eq13a}
\end{eqnarray}
where $\Gamma$ and $\Gamma_{\rm ph}^\g$ 
comes from  the impurity scattering and 
and the e-p interaction. 
$\Gamma_{\rm ph}^\g$ is evaluated as~\cite{Suzumura_PRB_2018}
\begin{eqnarray}
  \Gamma_{\rm ph}^\g &=& C_0 T|\xi_{\g,\bk}|  \; , 
 \label{eq:eq16a}
\end{eqnarray}
 where $\lambda = |g_{\bq}|^2/\omega_{\bq}$ (electron-phonon coupling ),  
 $\xi_{\g,\bk} = E_{\g}(\bk) - \mu$,  $C_0 = 6.25\lambda/(2\pi v^2)$,  
and $\lambda/2\pi v = 0.1$.~\cite{Rice,Gutfreund}  
  $\lambda$ becomes  independent of $|\bq|$  for a small $|\bq|$.
  We take $\Gamma = 0.0005$.

 Taking   $\mu$ as the chemical potential,    we obtain 
\begin{subequations}
\begin{eqnarray}
 & &  \frac{1}{N} \sum_{\bk} \sum_{\gamma}
  f(E_{\gamma}(\bk)- \mu) =  3  + \rho  \; ,
    \\ 
  & &   \int d \omega D(\omega) f(\omega- \mu) =   3  + \rho \; .
  \label{eq:mu} 
\end{eqnarray}
\end{subequations}
 $\rho (>0)$ denotes a doping per unit cell, 
 \suzum{where $\rho$ = 0 corresponds to  the  three-quarter-filled  band.} 
$D(\omega)$ denotes 
 density of states (DOS)  given by 
\begin{equation}
D(\omega) =  \frac{1}{N} \sum_{\bk} \sum_{\gamma}
  \delta \left( E_{\gamma}(\bk) - \omega \right) \; ,
\label{eq:DOS}
\end{equation}
 and  
 $\int d \omega \; D(\omega) = 4$.  
 Later, the present result  is compared with $\mu$   of   
  the doping for the Hall
  coefficient.~\cite{Kobayashi_Hall,Tajima_Hall}.

\section{Seebeck coefficient}  

 Since the electric current in the presence of the temperature gradient 
   is written as  $- L_{12}^{\nu} \nabla_\nu T/T$,~\cite{Ogata_Fukuyama}
    the sign of $L_{12}$  
      is positive (negative)          for the carrier being  hole (electron). 
 Thus, $\mu$ in the presence of $\rho$ is examined  
 to understand the effect of $\rho$  on the sign of $S$. 
 
\begin{figure}
  \centering 
\includegraphics[width=7cm]{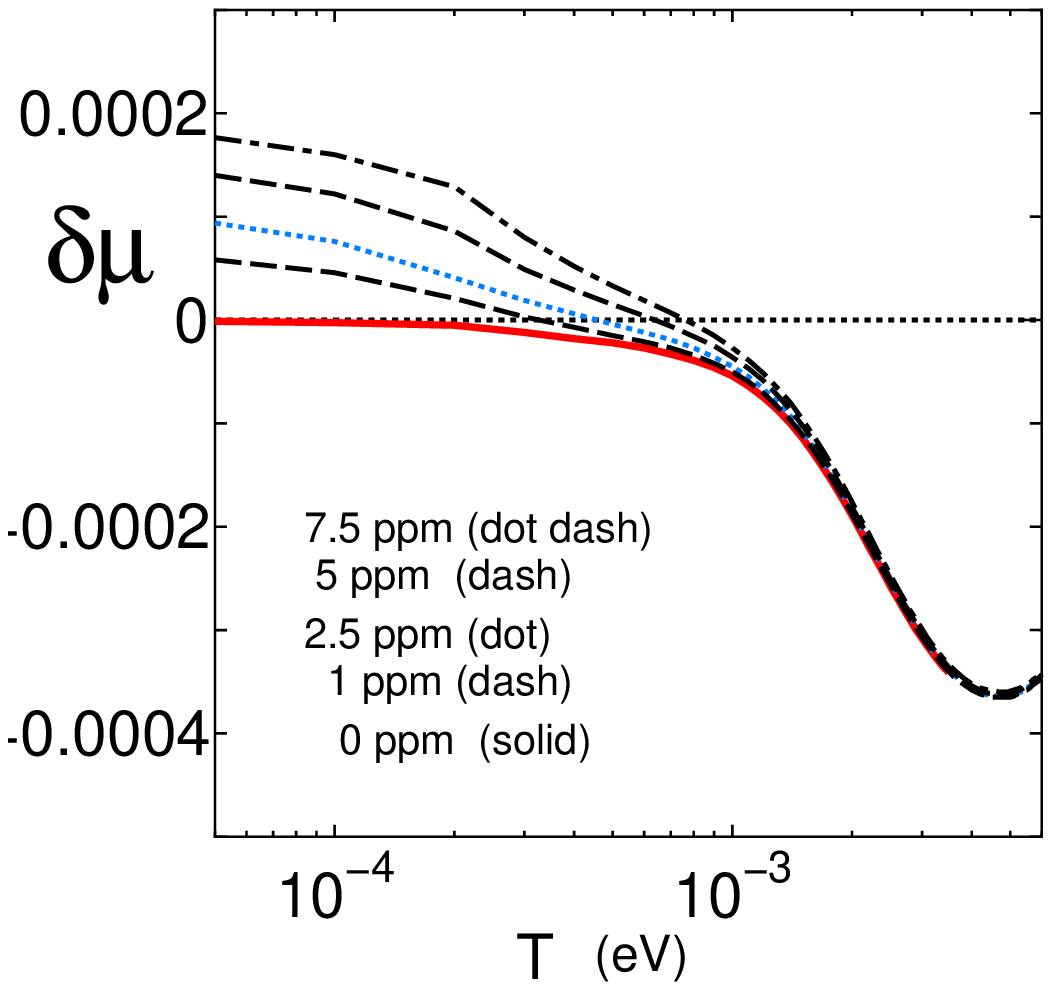}
     \caption{(Color online )
Chemical potential $\delta \mu =\mu -\mu_0$ 
 as a function of log $(T)$ 
 with the fixed $\rho$ = 0, 1, 2.5, 5,  and 7.5  ppm,    
  where  $\muz$ = 0.16794 denotes $\mu$ at $T$ = 0 and $\rho$ = 0 ppm. 
  The horizontal dot line denotes $\delta \mu = 0$.
For $\rho=0$,  $\delta \mu < 0$ and 
 $\delta \mu$ increases with increase of $\rho$.
}
\label{fig2}
\end{figure}

In Fig.~\ref{fig2},  the chemical potential defined by 
 $\delta \mu =\mu -\mu_0$ 
 is shown as a function of log($T$) 
 with the fixed $\rho$ = 0, 1, 2.5,  5, and 7.5 ppm.   
 \suzu{$\muz$ = 0.16794} denotes $\mu$ at $T$ = 0 and $\rho$ = 0 ppm. 
 $\delta \mu$ at $T=0$ is given  as follows.  
From DOS $\simeq 400 |\omega|$ for small $\omega$, we find 
 $\delta \mu \simeq \sqrt{\rho / 2}  \cdot 10^{-4}$ 
 with $\rho$ ppm,
 since 
 \suzum{L.H.S. of Eq.~(\ref{eq:mu}) 
    for small $\omega$ is 
 estimated as $ 3 + 200 \omega^2$ with $\omega = \delta \mu$. } 
 Note that $T_0$ defined by $\delta \mu (T_0) = 0$ is estimated as  
  $T_0 \simeq$  0, 0.00032, 0.00046, 0.00063, and 0.00076
 for $\rho$ = 0, 1, 2.5, 5, and 7.5 ppm respectively. 
 A visible increase of $\mu$  by $\rho$ is seen at low $T$. 
  With increasing $T$, 
  $\mu (T)$ decreases monotonously     
  and  the difference in these chemical potentials  
   becomes negligibly small for $T > 0.002$.   

\begin{figure}
  \centering 
\includegraphics[width=7cm]{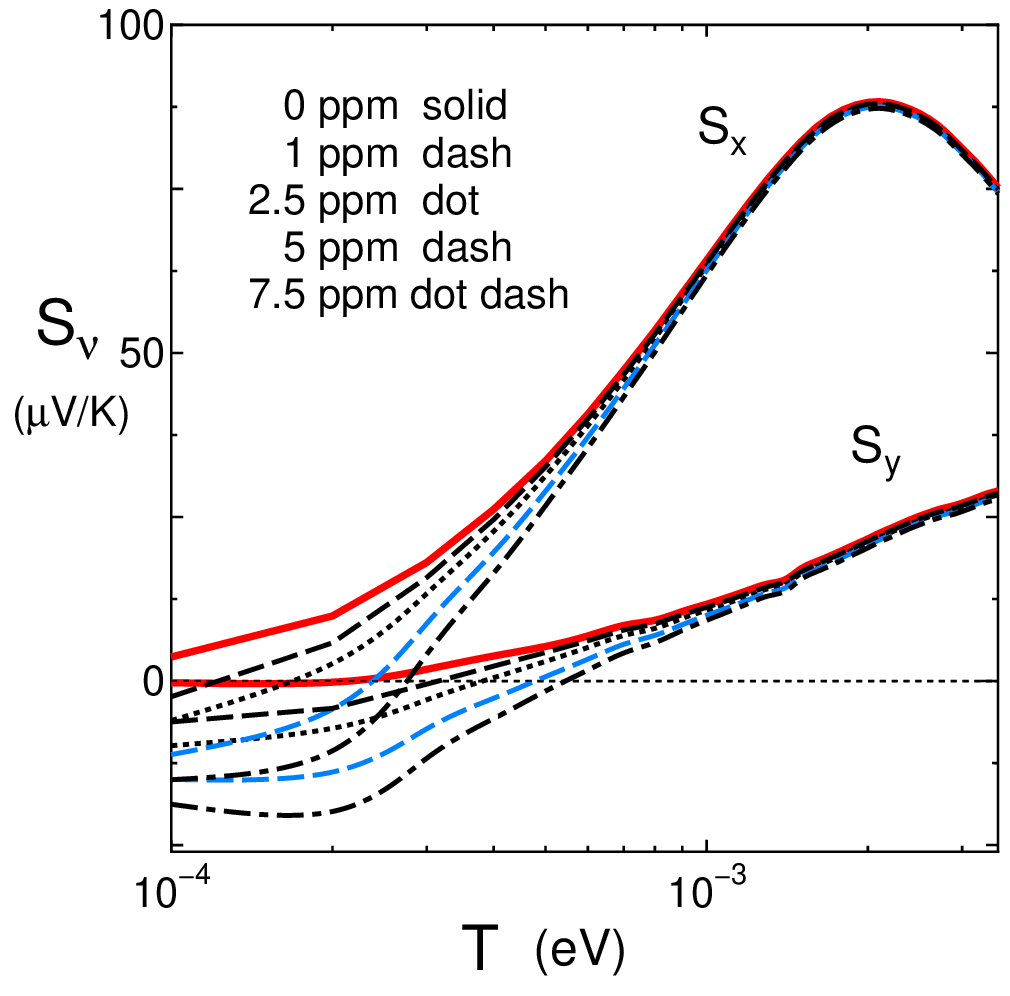}
     \caption{(Color online )
 $T$  dependence of $S_{\nu}(T)$  ($\nu$ = $x$ and $y$)
  as a function of log ($T$)
 for $\rho$ = 
0, 1, 2.5, 5,  and 7.5  ppm.
}
\label{fig3}
\end{figure}

In Fig.~\ref{fig3}, 
 $S_{\nu}(T)$  ($\nu$ = $x$ and $y$)
    as a function of log ($T$) is shown 
       for $\rho$ = 0, 1, 2.5, 5 and 7.5 ppm.
 $S_x(T)$  increases  and takes a maximum at $T \sim$ 0.0021.
At low temperature, $\rho$ dependence is noticeable,   
 where  the decrease of $S_x(T)$  is  large  
    for larger $\rho$. 
 $S_y(T)$  also increases  and takes a broad peak 
 (above the present scale of the figure). 
 A similar  $\rho$ dependence of $S_y(T)$ is seen 
 at low $T$.   
We define  a critical temperature $T_{c}$  by  
\begin{eqnarray}
  S_{\nu}(T_c^\nu) = 0 \; , 
  \label{eq:Tc}
\end{eqnarray}
\suzu{ 
 where $S_{\nu}(T) > 0 (<0)$ for $T > T_c^\nu (T < T_c^\nu)$.
 $T_c^\nu$ increases with increasing $\rho$. 
  In case of $\nu = x$,  $T_c^x \times 10^{4} \simeq$ 
 1.3, 1.8, 2.4, and 2.8. 
   for  $\rho$ =   1, 2.5, 5,  and 7.5  ppm.
  In case of $\nu = y$,  $T_c^y \times 10^{4} \simeq$ 
 1.9, 3.2, 3.8, 4.8, and 5.5  
   for  $\rho$ = 0,  1, 2.5, 5,  and 7.5   ppm.
}

\begin{figure}
  \centering 
\includegraphics[width=7cm]{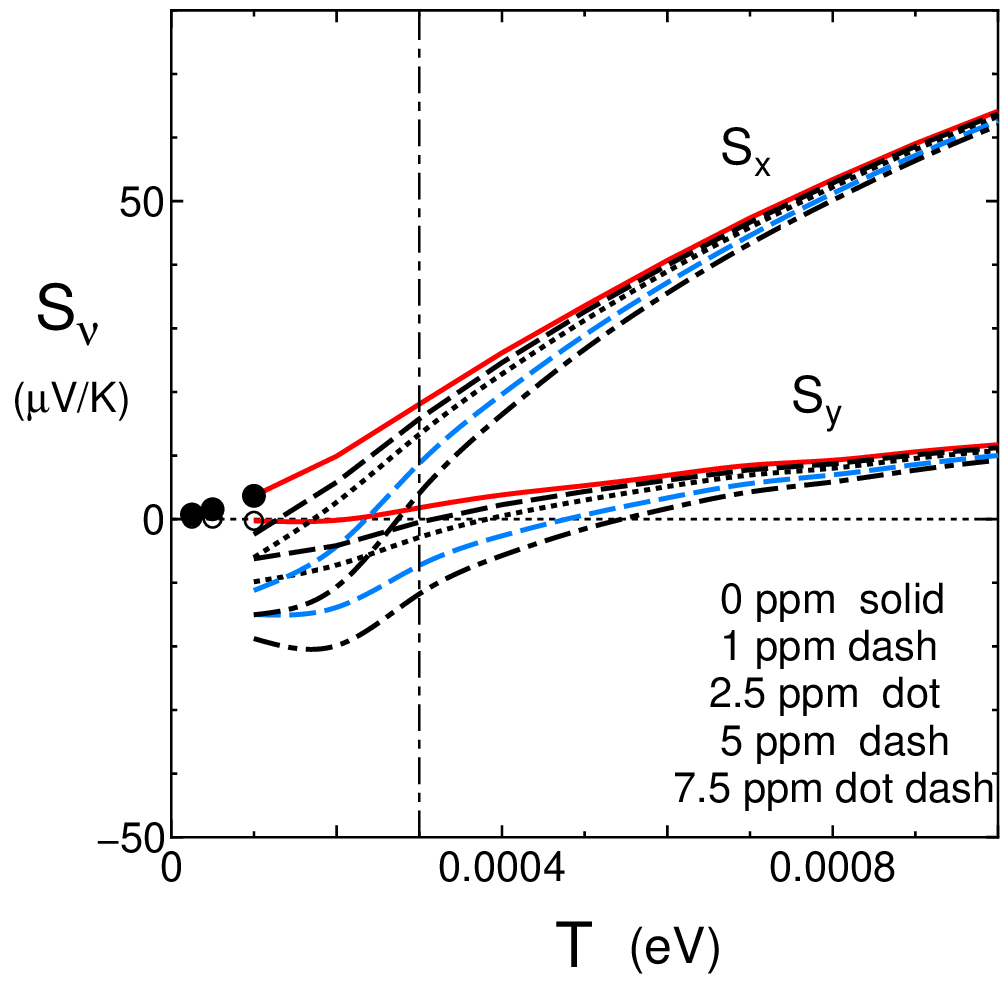}
     \caption{(Color online )
 $T$  dependence of $S_{\nu}(T)$  ($\nu$ = $x$ and $y$)
  in the linear scale of  $T$
     for fixed $\rho$ = 0, 1, 2.5, 5,  and 7.5  ppm. 
   The closed circles show the detail calculation of $S_x$ at low 
    temperatures, $T$ = 0.0001, 0.00005, and 0.000025. 
  An open circle denotes $S_y < 0$  
 for $T$ = 0.0001 and $S_y \simeq 0$ at lower $T$ 
 within the numerical accuracy.
}
\label{fig4}
\end{figure}

To see the details of the  behavior of $S_\nu$ at low temperature, 
in Fig.~\ref{fig4},
 $T$ dependence  of  $S_{\nu}$  ($\nu$ = $x$ and $y$)
    is shown in the linear scale of $T$.
 A detail calculation at lower $T$ is shown  only for $\rho = 0$ 
 by closed circles, which shows that 
 $S_x > 0$ for  $\rho = 0$ 
 even in the limit of 
 $T \rightarrow 0$.   
The negative  $S_x (< 0)$ at low $T$ is obtained 
 only in the presence of  doping ($\rho \not= 0$).  
However $T_c^y (\not= 0)$ does exists  for  $\rho =0$ 
 as shown by an open circle, which takes a minimum with 
  $S_y < 0$ at  $T \sim 0.0001.$

One finds that 
  $S_{\nu}$ away from $T_c$ is convex (concave) upward for
  $T > T_c^\nu  (T < T_c^\nu)$. 
The vertical (dot-dash) line corresponds to $T$ = 0.0003, 
  below which  a crossover from  $S_x >0$ to $S_x<0$ occurs
 for  $\rho < 7.5$ ppm.  
  The sign of the Seebeck coefficient, which is given by 
    $S_x <0$ for $T < T_c$ 
  and $S_x > 0$ for $T > T_c$,  
    comes from  the competition 
     between the conduction and valence bands,  
    as seen  from Eq.~(\ref{eq:L12}).  
   For $S_x <0$  at low $T$, 
  the contribution of  the conduction band (electron) 
   is larger than that of the valence band,   
 while 
  the contribution of  the valence band 
  is larger  than that of the conduction band (electron) 
   for  $S_x > 0$  at high $T$. 
 Similar  behaviors are seen for $S_y$.

We note   the effect of the e-p interaction on $S_{\nu}$  
 expected at high $T$.
 It is found that 
 the effect of the e-p interaction on $S_x$ ($S_y$) 
  appears   for $T > 0.001$ ($T > 0.0015$), where 
 $S_\nu$  with e-p interaction is 
  reduced compared with  $S_\nu$ in the absence of the e-p interaction.
 Since such a region of temperature is larger than 
 the temperature relevant to the present  doping effect, 
 the effect of the e-p interaction can be neglected 
 in Fig.~\ref{fig4}.

\begin{figure}
  \centering 
\includegraphics[width=8cm]{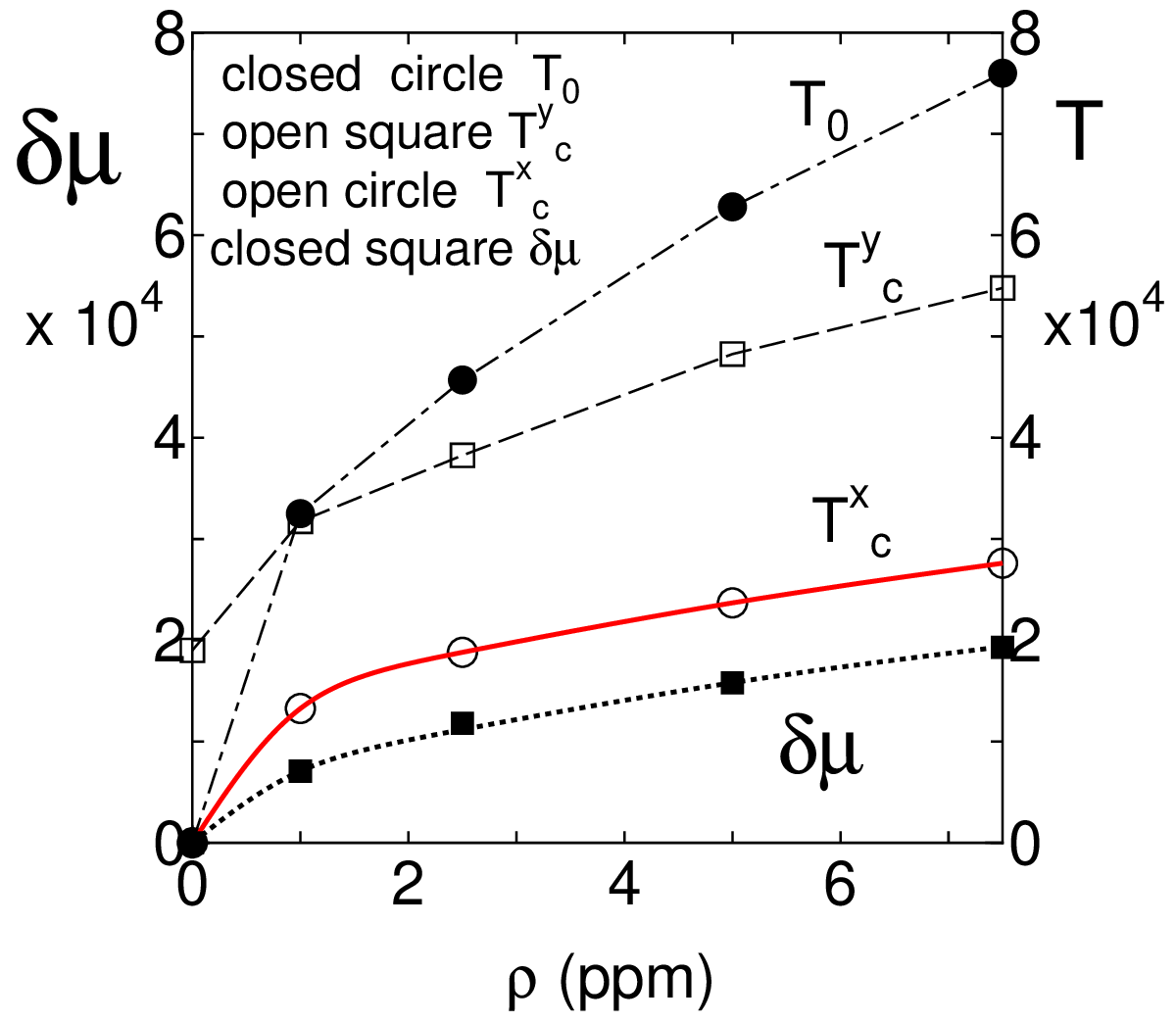}
     \caption{(Color online )
 $\rho$ (ppm) dependence of $\delta \mu$ at $T$ = 0 (left axis), 
 $T_0$ (right axis), and  $T_c^\nu$ (right axis).
  $T_0$ is estimated from  $\mu (T_0) = \muz$. 
 \suzu{The dot line is obtained by $(\rho/2)^{1/2}$.
 The  dot-dash, dash, and solid lines  denote 
 interpolations of respective data.}
}
\label{fig5}
\end{figure}

In Fig.~\ref{fig5},
  $\delta \mu$ (eV) at $T=0$,  $T_0$, 
    $T^x_c$, and  $T^y_c$  are shown            
         as a function of $\rho$ (ppm). 
 The chemical potential $\delta \mu$ depends on both  $\rho$ and $T$, i.e., 
    $\delta \mu (\rho, T)$ (Fig.~\ref{fig2}). 
 With increasing $\rho$ with fixed $T$, $\delta \mu (\rho,T)$ increases, 
 where  
      $\delta \mu(0,0) = 0$   from the definition  of Eq.~(\ref{eq:mu}).
  $\delta \mu (\rho,0)$ as a function of $\rho$ 
      increases  as shown by 
    $\delta \mu \cdot 10^{4} \simeq \sqrt{\rho / 2} $ 
        with $\rho$ ppm from  Eq.~(\ref{eq:mu}). 
 First, we discuss  $T_0$ corresponding to   $\mu = \muz$ in Fig.~\ref{fig2}, 
 which is shown by closed circles  in Fig.~\ref{fig5}. 
  The Hall coefficient $\sigma_{\rm H}$ shows  the sign change at $T=T_0$. 
     Hole like behavior is obtained 
        for $T > T_0$  due to $\sigma_{\rm H} > 0$, while 
        electron behavior is obtained 
        for $T < T_0$  
 due to $\sigma_{\rm H} < 0$.\cite{Kobayashi_Hall,Tajima_Hall} 
  As shown in Fig.~\ref{fig5}, 
 we find that $T_c^\nu$ is always lower than $T_0$, 
  where   $S_\nu(T_c^\nu) = 0$. 
 This means that $S_\nu(T_0) > 0$, suggesting that 
the contribution of the valence band 
           is larger than that of the electron band 
         due to an asymmetry  of DOS 
                with respect to $\omega = 0$.\cite{JPSJ_2024}

Since $T_c^x < T_0$, there are the following three temperature  regions 
 for each $\rho$:  
 In region I given by  $T_c^x < T_0 <T$, 
   $S_x > 0$ and $\delta \mu < 0$.
In region II given by  $ T_c^x < T < T_0$, 
   $S_x > 0$ and $\delta \mu > 0$.
In region III given by  $T < T_c^x < T_0 $, 
   $S_x < 0$ and $\delta \mu > 0$.
The inequality of  $T^y_c > T^x_c$  is seen from 
     $S_x > S_y$ in 
      Figs.~\ref{fig3} and \ref{fig4}, which comes from 
 the difference in the velocity [Eq.~(\ref{eq:spectral_def})].

\section{Summary and Discussion}
 In summary, using a tight-binding model derived from first principles, 
  we examined the doping  effect on $S_\nu$ of the 3/4 filled 
  organic conductor  \ETb under hydrostatic pressure. 
  The  chemical potential increases by doping  $\rho (>0)$.  
 It is found that  $S_\nu$ decreases with increase of   $\rho$,  
 suggesting  the enhancement of the electron contribution. 
  In the presence of doping, there is   a sign change of $S_x$ 
 at $T = T_c^x$   increased  by $\rho$. 
 
 Here we compare our results with those of experiment.
Figures \ref{fig3} and \ref{fig4} show $S_x$ = 0 at $T \simeq$ 0.00028 
for $\rho$ = 7.5 ppm. 
The experiment by  Kitamura {\it et al.}~\cite{Tajima_Seebeck} 
 shows  $S_x$ = 0 at $T \simeq 3 K$.
The experiment by  Konoike {\it et al.}~\cite{Konoike2013} 
 shows  that $S_x$ decreases by  lowering  $T$ but remains 
 positive even at lower  temperature . 
We ascribe these differences to the 
 sample dependence. The former includes doping 
 ($\rho \simeq 7.5$ ppm), while  
  the latter corresponds to the absence of the doping ($\rho$=0).

\acknowledgements
One of the authors (Y.S.)  thanks N. Tajima  for useful discussions. 
This work is supported by Grants-in-Aid for Scientific Research from the Japan Society for 
the Promotion of Science (Grants No. JP23H01118 and No. JP25K07199), and 
JST-Mirai Program Grant (No. JPMJMI19A1).

\vspace{0.5cm}
{\bf  DATA AVAILABILITY}
\vspace{0.5cm}

The data that support the findings of this article are not
publicly available upon publication 
 because it is not technically feasible 
  and/or the cost of preparing, depositing, and
hosting the data would be prohibitive within the terms of this
research project. The data are available from the authors upon
reasonable request



\end{document}